\documentclass[conference,letterpaper]{IEEEtran}
\usepackage[T1]{fontenc}
\usepackage{amsmath,amssymb,amsthm}
\usepackage{booktabs}
\usepackage{tikz}
\usepackage{cite}
\usepackage[hidelinks]{hyperref}

\newtheorem{theorem}{Theorem}
\newtheorem{lemma}{Lemma}
\newtheorem{proposition}{Proposition}
\theoremstyle{remark}
\newtheorem{remark}{Remark}

\newcommand{\F}{\mathbb{F}}
\newcommand{\Z}{\mathbb{Z}}
\newcommand{\vn}[1]{\mathsf{#1}}
\DeclareMathOperator{\dist}{dist}

\begin{document}

\title{Small Counterexamples to the Li--Li Conjecture: Fifteen Vertices and Six Terminals}
\author{\IEEEauthorblockN{Xindan Zhang\IEEEauthorrefmark{1}, Baochun Li\IEEEauthorrefmark{1}, Zongpeng Li\IEEEauthorrefmark{2}}
\IEEEauthorblockA{\IEEEauthorrefmark{1}University of Toronto\\
\IEEEauthorrefmark{2}Tsinghua University}}
\maketitle

\begin{abstract}
Li and Li conjectured in 2004 that for multiple unicast sessions in undirected networks, network coding offers no advantage over fractional routing. Two recent disproofs give explicit examples on 165 and 182 vertices. We give one with 15 vertices, 34 edges of unit capacity shared by both directions, and 11 independent unicast demands. One rule defines both the graph and the demands: on the sites \(0,\dots,14\), a step of size 1, 4 or 6 is a physical edge if it stays in this range and a demand if it would leave it. The maximum common fractional routing rate is exactly \(27/28\), certified by edge prices and a matching flow. Every site of our code performs the same interpolation step over a small field. A binary vector-linear version delivers 758 bits per demand in 786 rounds, and the common coding rate approaches one. Decoding follows from a short linear-algebra argument. We also give three unicast sessions with six distinct terminals, on a 24-vertex network, for which a binary code attains \(168/43\) and routing at most \(82/21\). The conjecture is known to hold for at most five terminal locations, so six terminals and three sessions are the fewest possible.
\end{abstract}

\section{Introduction}
Network coding~\cite{acly} allows an intermediate vertex to combine information from different messages. In an undirected network, both directions of an edge share a single capacity. In 2004, Li and Li~\cite{lili} conjectured that for independent unicasts on such a network, fractional routing can achieve every rate vector achievable by coding. Harvey et~al.~\cite{hkl-tr,hkl} independently formulated the conjecture for the undirected \(k\)-pairs problem. Liu et~al.~\cite{lqll} proved it for networks with at most five terminal locations.

Two constructions disprove the unrestricted conjecture. Zhang et~al.~\cite{zll} give examples on 574 vertices with 84 distinct terminal leaves, 174 vertices with 42 sessions sharing terminal sites, and 165 vertices with 2,108 sessions. Braverman and He~\cite{bh} serve 157 sessions on a 182-vertex subgraph of the point--line incidence graph of \(\mathrm{PG}(2,9)\).

We give two small separations. The first has 15 vertices. Its 11 independent demands use 12 terminal locations. As in the 174-vertex example of Zhang et~al.~\cite{zll}, some demands share endpoints. Attaching leaves gives 22 distinct terminals on 37 vertices (Section~\ref{sec:remarks}).

\begin{theorem}\label{thm:main}
There is a simple, connected, nonplanar undirected graph with 15 vertices, 34 shared unit-capacity edges, and 11 independent unicast demands on which the maximum common fractional routing rate is \(27/28\). A zero-error binary vector-linear code attains \(758/786>27/28\), and the common coding supremum is one.
\end{theorem}

The second separation has the fewest terminals. By the result of Liu et~al.~\cite{lqll}, none exists with five terminal locations, and hence none with two sessions.

\begin{theorem}\label{thm:six}
There is a simple undirected graph with 24 vertices, 44 edges of integer capacity at most three, and three independent unicast demands with six distinct terminals on which the maximum common fractional routing rate is \(82/21\). A zero-error binary vector-linear code attains \(168/43>82/21\), and the common coding supremum is four.
\end{theorem}

\noindent Our contributions are as follows.
\begin{itemize}
\item \emph{An instance given by one rule} (Section~\ref{sec:instance}). On a line of 15 sites, steps of sizes 1, 4 and 6 are edges when they stay on the line and demands when they wrap around.
\item \emph{Exact routing rate with short certificates} (Section~\ref{sec:routing}). A parity argument proves the upper bound, and a flow on 51 paths attains it. Every optimal routing must use every short edge in both directions; the code uses each edge in one direction only.
\item \emph{A code in which every site performs the same step} (Section~\ref{sec:code}). Each site receives values of affine functions and evaluates them at new points. Over \(\F_3\) the operation is the same linear map at every site. Decoding follows from the dimension of the solution space of the closed system of local equations.
\item \emph{Three sessions on six terminals} (Section~\ref{sec:six}). The three sessions bundle ten unit demands on two mirrored halves, and every bit stream travels a shortest path. Edge prices bound the routing rate. One stream runs against the order of the others, so the code has feedback and is convolutional. We outline it and check it by computer.
\end{itemize}
Section~\ref{sec:model} defines the model. Section~\ref{sec:remarks} treats distinct terminals, the distance from planarity and the checks.

\section{Model}\label{sec:model}
A \emph{demand} specifies a source, an independent message, and one destination that must recover that message. Distinct demands may share a source or destination site. We call the undirected graph of physical links the \emph{supply graph}; every link has capacity one, shared by its two directions. In Section~\ref{sec:six} links have integer capacities, and a link of capacity \(c\) stands for \(c\) parallel links of capacity one.

\emph{Coding.} In a binary round an undirected link can carry at most one bit in total across its two directions. Which link carries a bit in which direction in each round is fixed in advance. A vertex may use its own inputs and bits received in earlier rounds. A code has common rate \(B/T\) if, for every choice of the messages of \(B\) bits each, every destination recovers its message exactly after \(T\) rounds. The \emph{common coding supremum} is the supremum of these rates over all codes. Our code is \emph{binary vector-linear}: it applies binary linear operations to blocks of bits.

\emph{Routing.} A fractional routing assigns to each demand nonnegative weights on paths from its source to its destination. The weights of all demands and of both directions that use an edge sum to at most one. The routing has common rate \(r\) if every demand has total weight at least \(r\).

\section{The 15-Vertex Instance}\label{sec:instance}
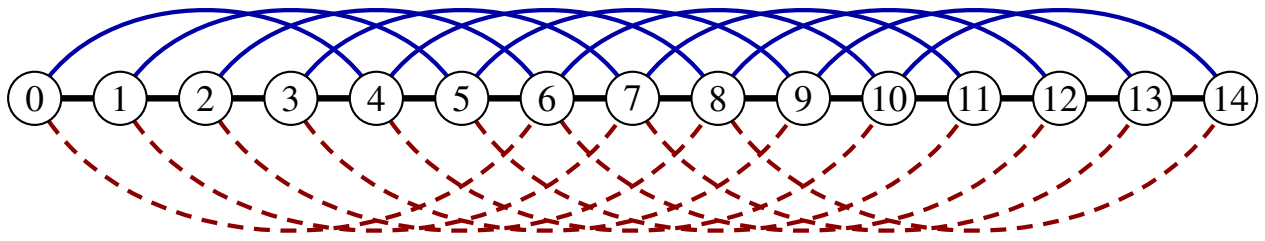
\begin{figure}[t]
\centering
\begin{tikzpicture}[x=0.565cm,y=0.565cm]
\foreach \v in {0,...,10} \draw[blue!65!black,thick] (\v,0) to[out=62,in=118] (\v+4,0);
\foreach \v in {0,...,8} \draw[red!55!black,thick,densely dashed] (\v,0) to[out=-62,in=-118] (\v+6,0);
\foreach \v in {0,...,13} \draw[very thick] (\v,0) -- (\v+1,0);
\foreach \v in {0,...,14} \node[circle,draw,fill=white,inner sep=0pt,minimum size=10pt,font=\scriptsize] at (\v,0) {\v};
\end{tikzpicture}
\caption{The supply graph: short edges \(\{v,v+1\}\) on the line, edges \(\{v,v+4\}\) above, and edges \(\{v,v+6\}\) below (dashed). Every edge has unit capacity shared by its two directions.}
\label{fig:graph}
\end{figure}

Let \(V=\{0,1,\dots,14\}\) and \(D=\{1,4,6\}\). For every \(v\in V\) and \(d\in D\):
\begin{itemize}
\item if \(v+d\le 14\), the supply graph has the edge \(\{v,v+d\}\);
\item if \(v+d\ge 15\), there is a demand from \(v+d-15\) to \(v\).
\end{itemize}
This gives \(14+11+9=34\) edges, drawn in Fig.~\ref{fig:graph}, and \(1+4+6=11\) demands, listed in Table~\ref{tab:demands}. We call edges with \(d=1\) \emph{short} and the others \emph{long}.

The graph is simple and connected, and it is triangle-free because no sum of two elements of \(D\) lies in \(D\). A triangle-free planar graph on \(n\ge3\) vertices has at most \(2n-4\) edges, and \(34>26\); hence the graph is nonplanar. Three demands start at site~0, and site~0 has only three incident edges.

\begin{table}[t]
\caption{The 11 demands and their priced distances (Lemma~\ref{lem:price})}
\label{tab:demands}
\centering
\footnotesize
\setlength{\tabcolsep}{3.5pt}
\begin{tabular}{@{}cll@{}}
\toprule
Step \(d\) & Demands \(s\to t\) & Distance\\
\midrule
1 & \(0\to14\) & 6\\
4 & \(0\to11,\ 1\to12,\ 2\to13,\ 3\to14\) & 5\\
6 & \(0\to9,\ 1\to10,\ 2\to11,\ 3\to12,\ 4\to13,\ 5\to14\) & 5\\
\bottomrule
\end{tabular}
\end{table}

It helps to close the line into a circle. The \emph{closed network} has the 45 arcs \(v\to v+d \pmod{15}\) for \(v\in V\) and \(d\in D\). Its 34 \emph{real} arcs, with \(v+d\le14\), are the edges oriented upward. Its 11 \emph{wrapping} arcs \(v\to v+d-15\) run from the destination of a demand back to its source. Every site has three incoming arcs, from \(v-1\), \(v-6\) and \(v-4\), and three outgoing arcs, to \(v+1\), \(v+6\) and \(v+4\).

\section{The Routing Rate}\label{sec:routing}
Give each short edge price one and each long edge price two. The prices sum to \(14+2\cdot(11+9)=54\). The price of a path is the sum of the prices of its edges.

\begin{lemma}\label{lem:price}
A path from \(s\) to \(t>s\) has price at least five if \(t-s\) is odd and at least nine, and at least six if \(t-s\ge14\). Each demand in Table~\ref{tab:demands} has a path of exactly the listed price, and the listed distances sum to 56.
\end{lemma}

\begin{proof}
Suppose that a path uses \(k\) short and \(\ell\) long edges, in either direction. Its price is \(k+2\ell\), and it moves by at most \(k+6\ell\). Long steps are even, so if \(t-s\) is odd then \(k\) is odd. With price at most four, \(k\) odd leaves \((k,\ell)\in\{(1,0),(1,1),(3,0)\}\), so the path moves by at most seven. With price at most five, \(\ell\le2\) and \(k+6\ell\le 5+4\ell\le13\). The paths \(0,4,10,14\) and \(0,6,10,11\) and \(0,4,8,9\) attain prices six, five and five for the three steps; translates serve the other demands. Finally \(6+4\cdot5+6\cdot5=56\).
\end{proof}

\begin{proposition}\label{prop:upper}
Every fractional routing has common rate at most \(27/28\).
\end{proposition}

\begin{proof}
Let a routing have common rate \(r\). Summing price times weight over all used paths, each demand contributes at least \(r\) times its distance, so the total is at least \(56r\). Summing instead over edges, each edge contributes its price times its total load, at most its price. Hence \(56r\le54\).
\end{proof}

A \emph{word} \((w_1,\dots,w_k)\) at a source \(s\) is the path \(s,\ s+w_1,\ s+w_1+w_2,\dots\). The \emph{reflection} \(\rho\) maps a path to its reversal under \(v\mapsto14-v\); it maps a word to its reversed word and maps the demand set to itself.

\begin{table}[t]
\caption{A flow at capacity 56 delivering 54 units per demand. Rows marked \(\rho\) also carry the reflected paths, with the same units, for the sources \(3-k\) (step 4) and \(5-i\) (step 6).}
\label{tab:flow}
\centering
\footnotesize
\setlength{\tabcolsep}{4.5pt}
\begin{tabular}{@{}lcccc@{}}
\toprule
Step 4: word & \(k=0\) & \(k=1\) & \(k=2\) & \(k=3\)\\
\midrule
\((-1,6,6)\) & 0 & 3 & 5 & 7\\
\((6,-1,6)\) & 11 & 11 & 11 & 11\\
\((6,6,-1)\) & 7 & 5 & 3 & 0\\
\((1,4,6)\), \(\rho\) & 14 & 17 & 16 & 15\\
\((4,1,6)\), \(\rho\) & 4 & 0 & 2 & 3\\
\midrule
Step 6: word & \(i=0\) & \(i=1\) & \(i=2\) & \\
\midrule
\((4,6,-1)\), \(\rho\) & 10 & 9 & 0 & \\
\((4,1,4)\), \(\rho\) & 28 & 33 & 37 & \\
\((1,6,1,1)\), \(\rho\) & 0 & 0 & 2 & \\
\((1,1,6,1)\), \(\rho\) & 12 & 12 & 15 & \\
\((1,1,1,6)\), \(\rho\) & 4 & 0 & 0 & \\
\midrule
Step 1: word & \multicolumn{4}{l}{units at source 0}\\
\midrule
\multicolumn{5}{@{}l@{}}{\((4,4,6)\colon 8,\ \ (6,4,4)\colon 8,\ \ (4,6,4)\colon 6,\ \ (6,6,1,1)\colon 6,\)}\\
\multicolumn{5}{@{}l@{}}{\((1,1,6,6)\colon 6,\ \ (6,1,1,6)\colon 3,\ \ (1,6,6,1)\colon 17\)}\\
\bottomrule
\end{tabular}
\end{table}

\begin{lemma}\label{lem:flow}
Table~\ref{tab:flow} defines 51 paths with positive weight. Each demand receives 54 units, each of the 34 edges carries exactly 56 units in its two directions together, and each path is a shortest path for the prices of Lemma~\ref{lem:price}.
\end{lemma}

\begin{proof}
In the step-4 table every source receives 54 units once reflections are counted. For example, source 0 receives \(0+11+7\) from the first three words, \(14+4\) from its own last two words, and \(15+3\) from the reflections of the source-3 words. In the step-6 table each column sums to 54, and the reflections serve the sources \(5,4,3\). The step-1 words sum to 54. The edge loads follow by summation; all are 56. Each word has price five for steps 4 and 6 and price six for step 1.
\end{proof}

Dividing by 56 gives a routing of common rate \(54/56=27/28\). With Proposition~\ref{prop:upper}, this proves the routing part of Theorem~\ref{thm:main}.

\begin{remark}\label{rem:both}
Every optimal routing uses every short edge in both directions. Let \(d_j\) be the number of demands with \(s\le j<t\); then
\[(d_0,\dots,d_{13})=(3,5,7,9,10,11,11,11,11,10,9,7,5,3),\]
and exactly \(d_j\) edges join \(\{0,\dots,j\}\) to \(\{j+1,\dots,14\}\). At rate \(27/28\) the two sides of Proposition~\ref{prop:upper} are equal. So every edge is full and every path with positive weight is shortest. A shortest path never uses a long edge downward. After one downward long step, a path of price five has price at most three left, so it rises by at most \(7-4<9\); a path of price six rises by at most \(12-4<14\). The net flow upward across this cut is \(54d_j/56\), and its \(d_j\) full edges carry \(d_j\) in total. Hence \(d_j/56\) units cross it downward, all on the short edge \(\{j,j+1\}\). The flow of Table~\ref{tab:flow} has these downward loads.
\end{remark}

\section{The Code}\label{sec:code}
Fix a field \(K\) with at least three elements and three distinct elements \(\lambda_0,\lambda_1,\lambda_2\in K\). Read site indices modulo 15, and put \(\ell(v)=\lambda_{\lfloor v/5\rfloor}\) for \(v\in V\). Sites that differ by 5 modulo 15 have distinct values of \(\ell\).

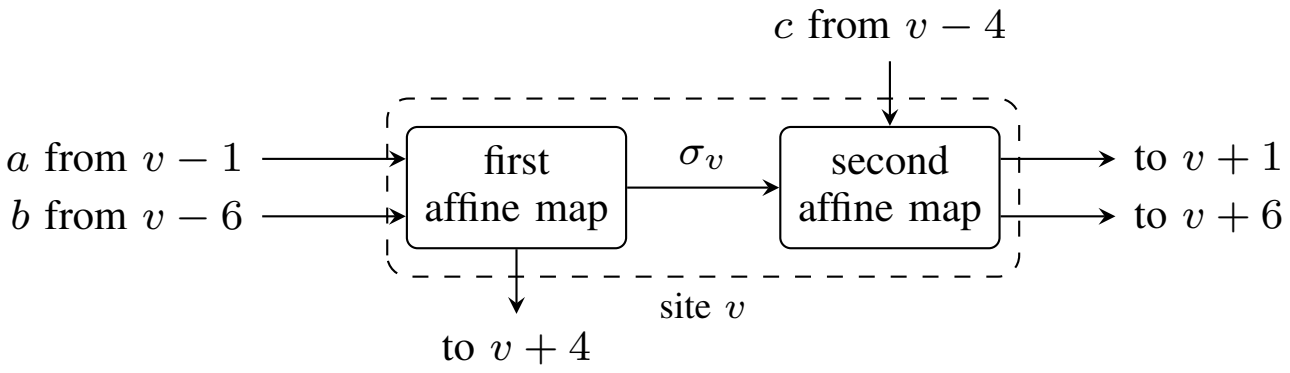
\begin{figure}[t]
\centering
\begin{tikzpicture}[scale=0.95,font=\footnotesize,>=stealth,
  box/.style={draw,rounded corners=2pt,minimum width=1.35cm,minimum height=0.75cm,align=center}]
\node[box] (col) at (0,0) {first\\affine map};
\node[box] (row) at (2.6,0) {second\\affine map};
\draw[->] (col) -- node[above]{\(\sigma_v\)} (row);
\draw[<-] (col.west) ++(0,0.2) -- ++(-1.0,0) node[left]{\(a\) from \(v-1\)};
\draw[<-] (col.west) ++(0,-0.2) -- ++(-1.0,0) node[left]{\(b\) from \(v-6\)};
\draw[->] (col.south) -- ++(0,-0.45) node[below]{to \(v+4\)};
\draw[<-] (row.north) -- ++(0,0.45) node[above]{\(c\) from \(v-4\)};
\draw[->] (row.east) ++(0,0.2) -- ++(0.8,0) node[right]{to \(v+1\)};
\draw[->] (row.east) ++(0,-0.2) -- ++(0.8,0) node[right]{to \(v+6\)};
\draw[dashed,rounded corners=4pt] (-0.9,-0.62) rectangle (3.5,0.62);
\node[font=\scriptsize] at (1.3,-0.82) {site \(v\)};
\end{tikzpicture}
\caption{The operation \eqref{eq:op} at site \(v\). The slope \(\sigma_v\) stays inside the site.}
\label{fig:site}
\end{figure}

\emph{The local operation.} Let site \(v\) receive \(a\), \(b\) and \(c\) on its incoming arcs from \(v-1\), \(v-6\) and \(v-4\). It computes
\begin{equation}\label{eq:op}
\begin{aligned}
\sigma_v&=\frac{a-b}{\ell(v-1)-\ell(v-6)},\\
x_{v+4}&=a+\bigl(\ell(v+4)-\ell(v-1)\bigr)\sigma_v,\\
x_{v+1}&=c+\bigl(\ell(v+1)-\ell(v-4)\bigr)\sigma_v,\\
x_{v+6}&=c+\bigl(\ell(v+6)-\ell(v-4)\bigr)\sigma_v,
\end{aligned}
\end{equation}
and sends \(x_{v+d}\) on its outgoing arc to \(v+d\), for \(d\in D\). Thus \(a\) and \(b\) are two values of an affine function with slope \(\sigma_v\), and the site evaluates it at a third point. It then evaluates a second affine function, with the same slope and known value \(c\), at two further points. Fig.~\ref{fig:site} shows this data flow.

\emph{The code on the supply graph.} Each source places its message, a symbol of \(K\), on the wrapping arc that ends at it. The sites execute \eqref{eq:op} in the order \(0,1,\dots,14\). Every value on a real arc is sent over the corresponding edge. Every destination outputs the value that it computes for the wrapping arc that starts at it. The order is valid: a site \(v\) reads its incoming arcs from \(v-1\), \(v-6\) and \(v-4\), each of which either comes from a smaller site or is a wrapping arc.

\emph{Closed assignments.} An assignment of values in \(K\) to the 45 arcs is \emph{closed} if at every site the three outgoing values are obtained from the three incoming values by \eqref{eq:op}.

\begin{lemma}\label{lem:closed}
There is an injective \(K\)-linear map from \(K^{11}\) to the set of closed assignments.
\end{lemma}

\begin{proof}
Every arc joins a \emph{row end} and a \emph{column end}. For the arcs \(v\to v+1\) and \(v\to v+6\) the tail is the row end; for the arc \(v\to v+4\) the head is the row end. In every case the column end \(y\) and the row end \(x\) satisfy \(y\equiv x+1\pmod 5\). Choose \(h\in K\) and \(u_k,r_k\in K\) for \(k\in\Z_5\), eleven scalars in all, and give the arc with row end \(x\) and column end \(y\) the value
\[
P(x,y)=r_y+\ell(x)\,u_y+\ell(y)\,u_{y-1}+\ell(x)\ell(y)\,h,
\]
with the indices of \(r\) and \(u\) taken modulo 5. These values are linear in the eleven scalars.

\emph{The assignment is closed.} The arcs with column end \(v\) are the arcs from \(v-1\) and \(v-6\) and the arc to \(v+4\). Their values are \(f(\ell(x))\) for the row ends \(x\), where
\(f(t)=r_v+\ell(v)u_{v-1}+t\,(u_v+\ell(v)h)\).
The arcs with row end \(v\) are the arc from \(v-4\) and the arcs to \(v+1\) and \(v+6\). Their values are \(g(\ell(y))\) for the column ends \(y\), where
\(g(s)=r_{v+1}+\ell(v)u_{v+1}+s\,(u_v+\ell(v)h)\).
Both maps are affine with slope \(u_v+\ell(v)h\), so \eqref{eq:op} recovers this slope as \(\sigma_v\) and returns the three outgoing values.

\emph{Distinct scalars give distinct assignments.} Fix \(k\in\Z_5\). The three column ends \(y\in\{k,k+5,k+10\}\) each meet the three row ends \(y-1\), \(y-6\), \(y+4\), which are the sites \(k-1,k+4,k+9\). On these nine arcs the values are \(F(\ell(x),\ell(y))\) with \(F(t,s)=r_k+t\,u_k+s\,u_{k-1}+ts\,h\), and both \(\ell(x)\) and \(\ell(y)\) take three distinct values. Interpolation on two of the row values and two of the column values recovers \(r_k\), \(u_k\), \(u_{k-1}\) and \(h\).
\end{proof}

\begin{lemma}\label{lem:decode}
For every choice of the 11 messages in \(K\), every destination outputs its message.
\end{lemma}

\begin{proof}
A closed assignment is determined by its values on the 11 wrapping arcs, because these values and \eqref{eq:op}, executed in the order \(0,\dots,14\), determine the values on all real arcs. So restricting closed assignments to the wrapping arcs is injective. Composed with the map of Lemma~\ref{lem:closed}, it gives an injective linear map from \(K^{11}\) to \(K^{11}\), which is therefore bijective. Given messages, choose the scalars whose closed assignment carries them on the wrapping arcs. The code computes exactly this assignment. In particular, at the tail of each wrapping arc it computes the value of that arc, which is the message placed at its head.
\end{proof}

\emph{The binary code.} Take \(K=\F_4=\{0,1,z,z+1\}\) with \(z^2=z+1\), and \((\lambda_0,\lambda_1,\lambda_2)=(0,1,z)\). A symbol is two bits, and multiplication by a fixed element of \(\F_4\) is \(\F_2\)-linear, so \eqref{eq:op} is binary vector-linear. Group the rounds into frames of two. With \(N\) batches of messages, site \(v\) processes batch \(b\) in frame \(b+v\) and sends the two bits of each outgoing real-arc symbol over its edge in that frame. An edge \(\{u,v\}\) with \(u<v\) carries one bit per round, only from \(u\) to \(v\). A site \(v\) needs the symbols of batch \(b\) from smaller sites, which they sent in earlier frames. The schedule uses \(N+14\) frames. With \(N=379\), every demand receives 758 bits in 786 rounds, and \(28\cdot758-27\cdot786=2>0\). As \(N\) grows the rate \(N/(N+14)\) tends to one.

\emph{The coding upper bound.} The three messages that start at site~0 are independent and must all leave site~0 through its three edges. In \(T\) rounds these edges carry at most \(3T\) bits, so \(B\le T\) for every code. This completes the proof of Theorem~\ref{thm:main}.

\begin{remark}\label{rem:ternary}
Over \(K=\F_3\) with \(\lambda_i=i\), the value \(\ell(v+5)-\ell(v)\) equals one for every \(v\). Hence the four differences in \eqref{eq:op} are \(1,1,1,2\) at every site, and the operation is the same everywhere:
\[
(x_{v+1},\,x_{v+6},\,x_{v+4})=(c+a-b,\ c-a+b,\ -a-b).
\]
\end{remark}

\section{Three Sessions on Six Terminals}\label{sec:six}
\begin{figure}[t]
\centering
\begin{tikzpicture}[x=1.4cm,y=1.4cm,
  v/.style={circle,draw,fill=white,inner sep=0pt,minimum size=9.5pt,font=\scriptsize},
  tm/.style={v,fill=black!16},
  c1/.style={line width=0.4pt},c2/.style={line width=1.15pt},c3/.style={line width=2.1pt}]
\newcommand{\halfnodes}[3]{%
\node[v] (x#2) at (#1*1,1) {\(\vn{x}#3\)};
\node[v] (b#2) at (#1*1.707,0.707) {\(\vn{b}#3\)};
\node[tm] (i#2) at (#1*2,0) {\(\vn{i}#3\)};
\node[v] (g#2) at (#1*1.707,-0.707) {\(\vn{g}#3\)};
\node[v] (q#2) at (#1*1,-1) {\(\vn{q}#3\)};
\node[v] (s#2) at (#1*0.293,-0.707) {\(\vn{s}#3\)};
\node[v] (c#2) at (#1*0.293,0.707) {\(\vn{c}#3\)};
\node[v] (z#2) at (#1*1,0.24) {\(\vn{z}#3\)};
\node[v] (y#2) at (#1*1,-0.26) {\(\vn{y}#3\)};
\node[tm] (a#2) at (#1*1,0.62) {\(\vn{a}#3\)};}
\newcommand{\halfedges}[1]{%
\draw[c2] (x#1)--(b#1)--(i#1)--(g#1) (o)--(c#1)--(x#1) (z#1)--(b#1) (z#1)--(g#1) (y#1)--(b#1) (x#1)--(a#1)--(z#1) (q#1)--(h);
\draw[c3] (g#1)--(q#1) (h)--(y#1);
\draw[c1] (q#1)--(s#1)--(o) (z#1)--(s#1) (z#1)--(c#1) (y#1)--(g#1) (y#1)--(s#1) (y#1)--(c#1);
\draw[c2] (S)--(q#1) (T)--(x#1);}
\node[v] (o) at (0,0) {\(\vn{o}\)};
\node[v] (h) at (0,-1.36) {\(\vn{h}\)};
\node[tm] (S) at (0,-1.95) {\(\vn{S}\)};
\node[tm] (T) at (0,1.36) {\(\vn{T}\)};
\halfnodes{-1}{L}{}
\halfnodes{1}{R}{'}
\halfedges{L}
\halfedges{R}
\end{tikzpicture}
\caption{The six-terminal instance. Thin, medium and thick lines have capacity one, two and three. The six terminals are shaded. The primed half is on the right, and the halves share \(\vn{o}\) and \(\vn{h}\).}
\label{fig:six}
\end{figure}
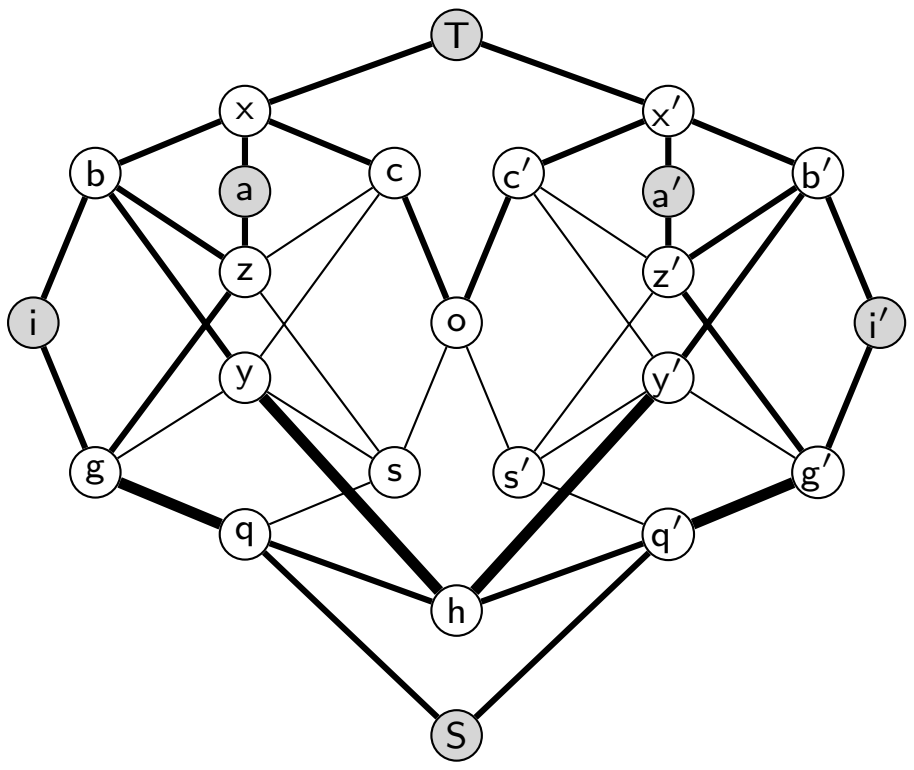

\emph{The instance.} A \emph{half} has twelve vertices and twenty edges: the cycle \(\vn{x},\vn{b},\vn{i},\vn{g},\vn{q},\vn{s},\vn{o},\vn{c}\), two vertices \(\vn{z}\) and \(\vn{y}\) that are each joined to \(\vn{b},\vn{g},\vn{s},\vn{c}\), and the paths \(\vn{x},\vn{a},\vn{z}\) and \(\vn{q},\vn{h},\vn{y}\). Take a half and a primed copy, and identify \(\vn{o}=\vn{o}'\) and \(\vn{h}=\vn{h}'\). Add a vertex \(\vn{S}\) joined to \(\vn{q},\vn{q}'\) and a vertex \(\vn{T}\) joined to \(\vn{x},\vn{x}'\). The graph has 24 vertices and 44 edges (Fig.~\ref{fig:six}). In each half the edges \(\vn{qs},\vn{so},\vn{zs},\vn{zc},\vn{yg},\vn{ys},\vn{yc}\) have capacity one, the edges \(\vn{gq}\) and \(\vn{hy}\) have capacity three, and the other eleven have capacity two. The four edges at \(\vn{S}\) and \(\vn{T}\) have capacity two. The demands are \(\vn{i}\to\vn{a}'\), \(\vn{a}\to\vn{i}'\) and \(\vn{S}\to\vn{T}\).

\begin{proposition}\label{prop:six}
Every fractional routing of these demands has common rate at most \(82/21\).
\end{proposition}

\begin{proof}
Give the edges \(\vn{xT}\) and \(\vn{x}'\vn{T}\) price two and every other edge price one. A half has total capacity \(7+2\cdot3+11\cdot2=35\), so price times capacity sums to \(2\cdot35+2\cdot2+2\cdot4=82\). We show that every demand has priced distance at least seven. Then \(21r\le82\) as in Proposition~\ref{prop:upper}.

A half is bipartite with classes \(\{\vn{x},\vn{i},\vn{q},\vn{o},\vn{z},\vn{y}\}\) and \(\{\vn{b},\vn{g},\vn{s},\vn{c},\vn{a},\vn{h}\}\). In a half, two vertices of one class without a common neighbor are at distance at least four, and two nonadjacent vertices of different classes are at distance at least three. Hence
\begin{align*}
\dist(\vn{i},\vn{o}),\ \dist(\vn{a},\vn{h}),\ \dist(\vn{q},\vn{x})&\ge4,\\
\dist(\vn{i},\vn{h}),\ \dist(\vn{a},\vn{o}),\ \dist(\vn{x},\vn{h})&\ge3.
\end{align*}
Delete \(\vn{S}\) and \(\vn{T}\) for the moment. Removing the primes maps every walk to a walk of the same length in one half, so these bounds hold in the union of the halves, and a path between the halves passes through \(\vn{o}\) or \(\vn{h}\). A path from \(\vn{i}\) to \(\vn{a}'\), or from \(\vn{a}\) to \(\vn{i}'\), therefore has length at least \(\min(4+3,\,3+4)=7\). In the same way \(\dist(\vn{q},\vn{x}')\ge\min(2+2,\,1+3)=4\).

Now restore \(\vn{S}\) and \(\vn{T}\). A path through \(\vn{S}\) contains \(\vn{q},\vn{S},\vn{q}'\), of price two, and a path through \(\vn{T}\) contains \(\vn{x},\vn{T},\vn{x}'\), of price four. Replacing them by \(\vn{q},\vn{h},\vn{q}'\) and \(\vn{x},\vn{c},\vn{o},\vn{c}',\vn{x}'\) does not raise the price, so the bounds above still hold. A path from \(\vn{S}\) to \(\vn{T}\) pays one at \(\vn{S}\), two at \(\vn{T}\), and at least four between \(\vn{q}\) or \(\vn{q}'\) and \(\vn{x}\) or \(\vn{x}'\).
\end{proof}

\begin{table}[t]
\caption{Paths in one half that attain \(82/21\), with amounts for capacities multiplied by 42. A word lists the vertices of a path.}
\label{tab:sixflow}
\centering
\footnotesize
\setlength{\tabcolsep}{4pt}
\begin{tabular}{@{}ll@{}}
\toprule
Ends & Paths and amounts\\
\midrule
\(\vn{a},\vn{o}\) & \(39\,\vn{axco},\ 12\,\vn{azco},\ 12\,\vn{azso}\)\\
\(\vn{a},\vn{h}\) & \(24\,\vn{axbyh},\ 18\,\vn{axcyh},\ 6\,\vn{azbyh},\ 6\,\vn{azsyh},\)\\
 & \(30\,\vn{azgqh},\ 15\,\vn{azsqh}\)\\
\(\vn{a},\vn{S}\) and \(\vn{a},\vn{T}\) & \(1\,\vn{azgqS},\ 1\,\vn{axT}\)\\
\(\vn{i},\vn{o}\) & \(3\,\vn{ibxco},\ 6\,\vn{igqso},\ 24\,\vn{ibzco},\ 6\,\vn{ibzso},\)\\
 & \(18\,\vn{igyso},\ 6\,\vn{igyco}\)\\
\(\vn{i},\vn{h}\) & \(33\,\vn{igqh},\ 48\,\vn{ibyh},\ 18\,\vn{igyh}\)\\
\(\vn{i},\vn{S}\) and \(\vn{i},\vn{T}\) & \(1\,\vn{igqS},\ 1\,\vn{ibxT}\)\\
\(\vn{x},\vn{q}\) & \(2\,\vn{xbigq},\ 2\,\vn{xazgq},\ 6\,\vn{xbyhq},\ 45\,\vn{xbzgq},\)\\
 & \(3\,\vn{xbzsq},\ 6\,\vn{xczgq},\ 18\,\vn{xcysq}\)\\
\bottomrule
\end{tabular}
\end{table}

The bound is attained. Take the paths of Table~\ref{tab:sixflow} in one half and their mirror images in the other. At each of \(\vn{o},\vn{h},\vn{S},\vn{T}\), join the paths from \(\vn{a}\) to the reversed mirror images of the paths from \(\vn{i}\), and the paths from \(\vn{i}\) to the reversed mirror images of the paths from \(\vn{a}\). Each of the first two demands receives \(63+99+1+1=164\) units. Reverse the paths between \(\vn{x}\) and \(\vn{q}\) and extend them by \(\vn{S},\vn{q}\) and \(\vn{x},\vn{T}\); the two halves carry \(2\cdot82=164\) units from \(\vn{S}\) to \(\vn{T}\). Every edge is then full, and \(164/42=82/21\). The two edges at \(\vn{S}\) have total capacity four, so no code exceeds rate four.

\begin{table}[t]
\caption{The twelve streams. Each travels uncoded before and after its base demand; the last two are uncoded throughout.}
\label{tab:streams}
\centering
\footnotesize
\setlength{\tabcolsep}{5pt}
\begin{tabular}{@{}llll@{}}
\toprule
Demand & Before & Base demand & After\\
\midrule
\(\vn{i}\to\vn{a}'\) & & \(\vn{i}\to\vn{a}'\) & \\
 & & \(\vn{i}\to\vn{o}\) & \(\vn{o},\vn{c}',\vn{x}',\vn{a}'\)\\
 & \(\vn{i},\vn{b},\vn{y},\vn{h},\vn{y}'\) & \(\vn{y}'\to\vn{a}'\) & \\
 & \(\vn{i},\vn{g},\vn{q},\vn{h}\) & \(\vn{h}\to\vn{z}'\) & \(\vn{z}',\vn{a}'\)\\
\midrule
\(\vn{a}\to\vn{i}'\) & & \(\vn{a}\to\vn{i}'\) & \\
 & \(\vn{a},\vn{x},\vn{c},\vn{o}\) & \(\vn{o}\to\vn{i}'\) & \\
 & & \(\vn{a}\to\vn{y}\) & \(\vn{y},\vn{h},\vn{y}',\vn{b}',\vn{i}'\)\\
 & \(\vn{a},\vn{z}\) & \(\vn{z}\to\vn{h}\) & \(\vn{h},\vn{q}',\vn{g}',\vn{i}'\)\\
\midrule
\(\vn{S}\to\vn{T}\) & \(\vn{S},\vn{q}\) & \(\vn{q}\to\vn{x}\) & \(\vn{x},\vn{T}\)\\
 & \(\vn{S},\vn{q}'\) & \(\vn{q}'\to\vn{x}'\) & \(\vn{x}',\vn{T}\)\\
 & \multicolumn{3}{l}{\(\vn{S},\vn{q},\vn{g},\vn{z},\vn{b},\vn{x},\vn{T}\)}\\
 & \multicolumn{3}{l}{\(\vn{S},\vn{q}',\vn{g}',\vn{z}',\vn{b}',\vn{x}',\vn{T}\)}\\
\bottomrule
\end{tabular}
\end{table}

\emph{Reduction to ten base demands.} We outline the code. Each demand splits its message into four bit streams. Table~\ref{tab:streams} assigns each stream to a \emph{base demand}: the stream travels uncoded to the source of its base demand, is carried by the base code, and travels uncoded to its destination. Two streams of \(\vn{S}\to\vn{T}\) are uncoded throughout. The uncoded hops use 38 units of capacity. This leaves one unit on each of the 40 edges of the two halves, and on these units the base code must serve the ten base demands of Table~\ref{tab:streams} at one bit per round each. Their distances sum to \(2(4+3+3+4)+2\cdot7=42\), so routing cannot serve them on 40 edges. This is the gap between \(21\cdot4=84\) and \(82\).

\emph{The base code.} Let \(\tau\) delay a stream by a fixed number of rounds. Every edge of a half carries one stream, a combination of the ten base streams with coefficients in \(\F_2(\tau)\), computed by its sender from streams that the sender knows. A \emph{forward} half serves the base demands \(\vn{i}\to\vn{o}\), \(\vn{a}\to\vn{y}\), \(\vn{z}\to\vn{h}\) and \(\vn{x}\to\vn{q}\). From the crossing streams \(\alpha\), which enters at \(\vn{a}\), and \(\beta\), which enters at \(\vn{i}\), it forms the mixtures
\[\alpha+\tau^2\beta \text{ at } \vn{o},\qquad \alpha+\beta \text{ at } \vn{h}.\]
Each vertex applies an invertible linear map to its incoming and native streams. The right half runs these maps backwards, with \(\tau^{-1}\) in place of \(\tau\). Since \(\tau^{-2}(\alpha+\tau^2\beta)=\beta+\tau^{-2}\alpha\), it receives, up to the factor \(\tau^{-2}\) at \(\vn{o}\), the mixtures of the pair \((\beta,\alpha)\). It delivers \(\beta\) at \(\vn{a}'\) and \(\alpha\) at \(\vn{i}'\), and it serves its four base demands.

\emph{Feedback.} The left half must serve \mbox{\(\vn{q}\to\vn{x}\)} instead of \mbox{\(\vn{x}\to\vn{q}\)}. It keeps the equations of a forward half and solves them along the path \(\vn{q},\vn{s},\vn{z},\vn{b},\vn{x}\) for the opposite direction of this stream. The 106 stream variables of the code then depend on one another along seven directed cycles. All lie in the left half, pass through one variable, and have total delay \(\tau\) or \(\tau^2\). Such codes are convolutional~\cite{km}. Let \(\tau\) be nine rounds. As in retiming~\cite{ls}, each variable can be delayed by a fixed number of rounds so that every bit sent depends only on bits of earlier rounds. Every stream then reaches its destination at most 47 rounds late. With \(N=1974\) bits per stream, each demand delivers \(4N=7896\) bits in \(N+47=2021\) rounds. This is the rate \(168/43\), and \(21\cdot168-82\cdot43=2>0\). As \(N\) grows the rate tends to four. Section~\ref{sec:remarks} describes how we checked the code.

\section{Remarks}\label{sec:remarks}
\emph{Distinct terminals.} In the 15-vertex instance, attach to each demand a new source leaf and a new destination leaf, joined by unit edges to its old source and destination. This gives 37 vertices and 56 edges, and the demands now have 22 distinct terminals. With price zero on the leaf edges the bound of Proposition~\ref{prop:upper} is unchanged, and the flow of Lemma~\ref{lem:flow} extends, so the routing rate stays \(27/28\). One more frame suffices: a source leaf sends batch \(b\) in frame \(b\), and every old site works one frame later than before. Then \(N=406\) gives \(812/842>27/28\).

\emph{Distance from planarity.} In the 15-vertex graph, deleting one vertex leaves at least 28 edges on 14 vertices, more than the triangle-free planar bound of 24. Deleting two vertices leaves at least 22 edges on 13 vertices, which is the bound. Equality requires two nonadjacent vertices of degree six; the degree-six vertices are 6, 7 and 8, so the pair is \(\{6,8\}\). A triangle-free plane graph meeting the bound has only faces of length four and is bipartite, but the 5-cycle \(0,1,2,3,4\) survives. So at least three deletions are needed, and three suffice, for example \(\{2,7,10\}\).

\emph{Checks.} All certificates for Theorem~\ref{thm:main} are finite. We also checked them by computer: the graph properties, the distances, the 51 paths and their loads, the optimum \(27/28\) by linear programming for both the instance and its leaf version, and decoding over \(\F_3\) for all \(3^{11}\) inputs. The Lean~4 kernel checks the finite separation of Theorem~\ref{thm:main}: the step rule, locality and exact decoding of the binary code for all messages, the schedule and shared capacity, the price bound for every routing, and the 51-path flow. It also checks the finite separation of Theorem~\ref{thm:six}. Every relation is computed at one vertex from streams known there, every edge carries as many streams as its capacity, and every relation has positive delay. Every message is decoded within 2021 rounds, no routing exceeds \(82/21\), and a flow attains it. A script repeats these checks. It and the list of variables are available with the Lean files.\footnote{\url{https://github.com/iqua/li-li-conjecture}. OpenAI's GPT-6.3 Astra assisted in developing the proofs and the Lean code.} We do not claim that 15 or 24 vertices are minimal.

\end{document}